# CFD-Derived versus Uniform Static Pressure Loading in Biomechanical Modelling of Abdominal Aortic Aneurysms

Mohammad Najafidoust* [0000-0002-6659-3000], Benjamin Fritz Zwick [0000-0003-0184-1082], Mostafa Jamshidian [0000-0002-5166-171X], Adam Wittek [0000-0001-9780-8361], Karol Miller [0000-0002-6577-2082]

Intelligent Systems for Medicine Laboratory (ISML), The University of Western Australia, Perth, WA, Australia
mohammad.najafidoust@uwa.edu.au

**Abstract.** Determining which Abdominal Aortic Aneurysm (AAA) patients require surgical intervention and which should undergo surveillance represents a significant clinical challenge. Biomechanics contributes to resolving this issue by calculating stress, strain, and wall tension within the aneurysmal wall to evaluate rupture risk. Current computational models assume a constant, uniform hydrostatic blood pressure as the applied load; however, complex haemodynamic patterns may result in non-uniform pressure distributions on the wall surface.

To evaluate the validity of the uniform wall pressure assumption, we performed a steady-state computational fluid dynamics (CFD) analysis of blood flow through five patient-specific AAA geometries. We used the finite volume software STAR-CCM+ on domains reconstructed from computed tomography angiography (CTA) datasets. We analysed the resulting pressure distributions acting on the AAA walls using MATLAB, employing descriptive statistics to quantify local pressure deviations and frequency distribution analysis (histograms) to evaluate the overall pressure topology. We then compared the spatially varying pressure fields obtained from the CFD simulations at peak systole against the assumed uniform load of 120 mmHg.

Although we observed complex flow phenomena within the aneurysms, the absolute magnitude of spatial pressure variations across the five patients was biomechanically negligible, with the spatial pressure range (maximum minus minimum) between 0.15 and 0.42 mmHg. Furthermore, the local pressure deviation relative to the 120 mmHg baseline ranged from only 0.12% to 0.35%. Therefore, the assumption of a constant and uniform pressure load applied to the aneurysm wall in macroscopic biomechanical analyses is justified.

## 1 Introduction

Determining which abdominal aortic aneurysm (AAA) patients require surgery and which should undergo routine surveillance represents a significant clinical challenge.

In current clinical practice, the decision to surgically intervene is primarily based on the maximum transverse diameter of the aneurysm, with current clinical guidelines recommending repair when the diameter exceeds 5.5 cm in men or 5.0 cm in women, or expands by more than 1 cm per year [1]. However, clinical evidence demonstrates that maximum diameter alone is an insufficient predictor of rupture risk; approximately 10% to 17% of ruptured AAAs occur within the sub-threshold “grey zone” (4.0 to 5.4 cm) [2-4], while many larger aneurysms remain stable throughout a patient’s lifetime [1].

Biomechanics offers a more rigorous approach to resolving this issue, as it is widely accepted that rupture happens when the local wall stress exceeds the local wall strength [5, 6]. Consequently, researchers conducting patient-specific biomechanical analyses increasingly utilise computational methods, such as finite element analysis, to calculate the wall stress on AAAs. For example, Catlin et al. [7] validated the computational efficiency of linear stress recovery methods, demonstrating that their accuracy is not materially compromised by an unknown cardiac phase during static imaging. Fillinger et al. [8] utilised nonlinear hyperelastic models to track patients under observation, proving that peak wall stress is superior to maximum diameter for predicting future rupture. In a related in vivo analysis, Fillinger et al. [9] established that peak wall stresses are significantly higher in ruptured and symptomatic AAAs than in electively repaired ones, even within diameter-matched cohorts. Conversely, Leemans et al. [10] evaluated multiple computational indices and noted that while symptomatic aneurysms trend towards higher stresses, demonstrating significant added diagnostic value over maximum diameter alone remains a complex challenge requiring standardisation. To refine specific boundary condition assumptions, Liddelow et al. [11] proved that omitting the spine’s structural contact from AAA stress models has a negligible effect on maximum principal stress calculations. Maier et al. [12] advanced beyond pure stress calculations by factoring in patient-specific wall strength, demonstrating that the resulting rupture potential index (RPI) provides a highly reliable distinction between asymptomatic and symptomatic/ruptured cases. Singh et al. [13] compared these metrics in a diameter-matched study, concluding that while high peak wall stress increases the odds of rupture, the peak wall rupture index (PWRI) showed a less consistent independent association.

The vast majority of AAA computational simulations in the literature have relied on the assumption of a uniform static pressure load [8-13]. For instance, Joldes et al. [5] developed software called BioPARR for computing AAA wall stress by applying mean arterial pressure as a spatially uniform load across the internal aneurysm surface. In another study, Miller et al. [6] utilised a uniform mean arterial pressure load to evaluate wall stress distributions across a cohort of patients, ultimately concluding that stress magnitude alone does not consistently correlate with clinical symptoms. Alkhatib et al. [14] generated patient-specific structured hexahedral meshes of the aneurysm wall and likewise applied the mean arterial blood pressure (1/3 systolic pressure + 2/3 diastolic pressure) uniformly on the internal surface of the intraluminal thrombus in their structural models. More recently, Jamshidian et al. [15] developed a 7-line code in MATLAB that follows a similar approach to BioPARR and applies a uniform blood pressure as the loading condition.

Despite the widespread adoption of the uniform pressure assumption, which avoids the high computational cost of flow simulations, the physical reality of blood flow within an aneurysm involves complex flow patterns. As highlighted by fluid-structure interaction (FSI) and computational fluid dynamics (CFD) studies, patient-specific aneurysm geometries induce complex fluid kinematics [16]. The enlargement of the vessel lumen causes flow deceleration, boundary layer separation, and localised jet impingement, which are often exacerbated by geometric complexities such as aneurysm asymmetry and neck angulation [17]. These haemodynamic phenomena can generate spatially varying pressure fields, meaning the true mechanical load acting on the AAA wall is inherently non-uniform.

Previous investigations comparing static structural models to fully coupled FSI models have debated the significance of this non-uniformity. Leung et al. [18] found that flow-induced pressure variations in patient-specific models were small enough that they resulted in a negligible difference (less than 1%) in peak stress compared to static structural models.

While fluid-structure interaction analyses provide a comprehensive view of these dynamic forces, they are computationally expensive and complex to implement in routine clinical settings compared to the automated, uniform-pressure solid mechanics models currently utilised in software such as BioPARR [5]. This presents a critical, unresolved gap in the literature: What is the absolute magnitude of this spatial pressure variation, and is it severe enough to invalidate the uniform pressure assumption used in current AAA stress analyses, allowing highly efficient simulations?

To evaluate the validity of the constant wall pressure assumption, we performed a steady-state CFD analysis of blood flow through patient-specific AAA geometries. We utilised the finite volume solver STAR-CCM+ [19] to extract the precise flow physics and subsequently analysed the resulting spatial pressure distribution acting on the AAA wall using custom MATLAB code. By quantitatively comparing the spatially varying pressure distributions obtained from our CFD simulations at peak systole against a uniform baseline loading condition, we aim to definitively establish whether the uniform pressure assumption is justified for the macroscopic biomechanical assessment of AAA rupture risk.

# 2 Methods

## 2.1 Geometry Extraction

The CTA images used in this study were obtained from a publicly available dataset of AAA patients (https://zenodo.org/records/19182978) [20, 21]. These images were acquired for previous studies by our research group at Fiona Stanley Hospital (Perth, Australia), the Medical University of Innsbruck (Innsbruck, Austria), and University Hospitals Leuven (Leuven, Belgium), where informed consent was obtained from all participants. The original data collection was conducted in accordance with the Declaration of Helsinki, and the protocols were approved by Human Research Ethics and Governance at South Metropolitan Health Service (HREC-SMHS) (approval code

RGS3501), the Human Research Ethics Office at The University of Western Australia (approval code RA/4/20/5913), the Ethics Committee of Medical University of Innsbruck (approval code 1271/2023), and the Ethics Committee of University Hospitals Leuven (approval code S63163). We selected five patients from this dataset. To reconstruct the 3D fluid domains, we processed the CTA images using 3D Slicer [22] and the BioPARR software pipeline [5]. We isolated the inner wall surface (representing the lumen-blood interface) from the BioPARR outputs to serve as the external boundary for our CFD analysis. Fig. 1 illustrates the morphological variations across the five selected patient models.

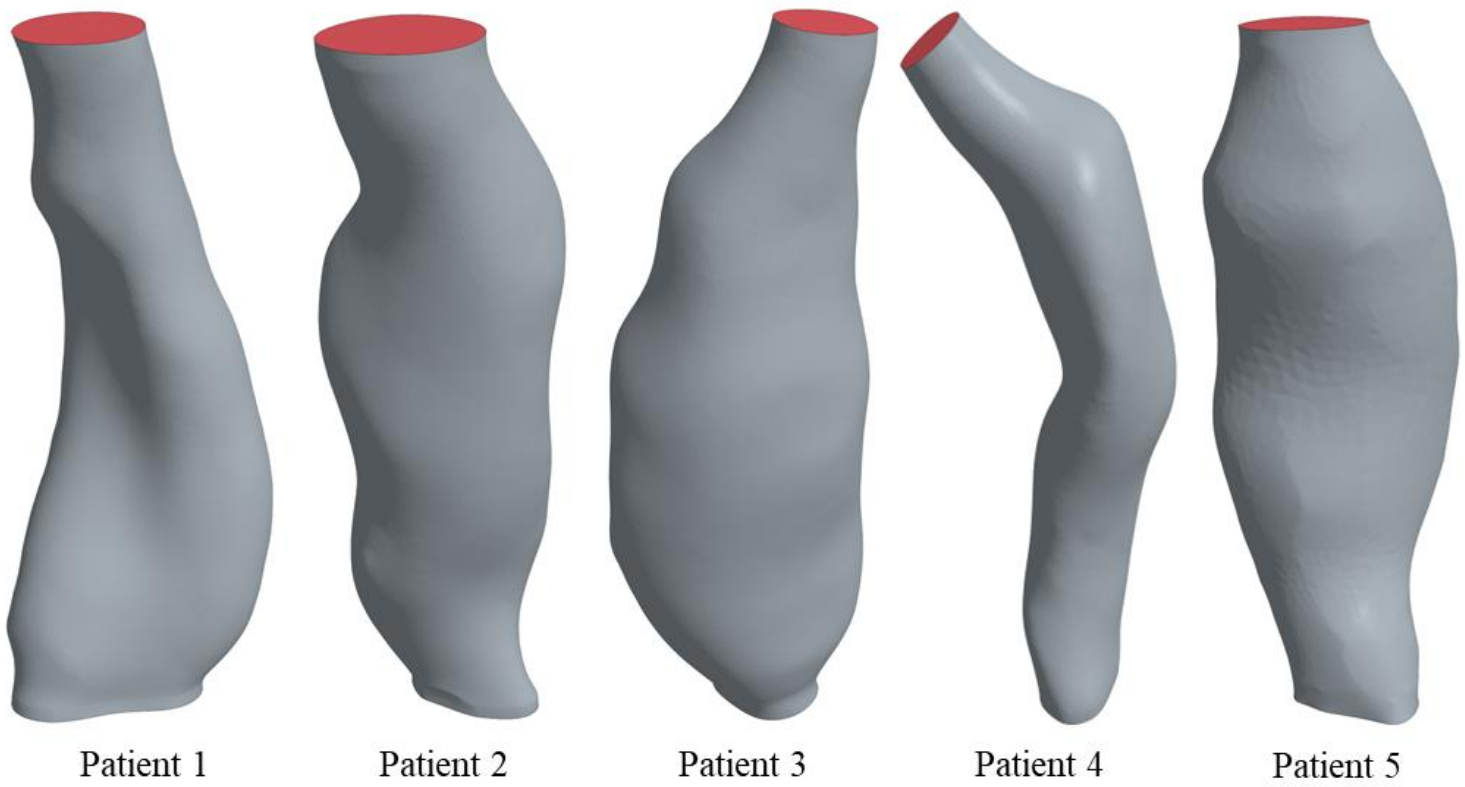

**Fig. 1.** Reconstructed 3D patient-specific AAA fluid domains. Extracted from CTA data using the BioPARR pipeline [5], these models represent the isolated lumen-blood interface. Prior to spatial discretisation, the five selected patient geometries highlight distinct morphological variations in tortuosity, neck angulation, and sac expansion.

## 2.2 Boundary Conditions

We modelled the blood as an incompressible, Newtonian fluid with a density of 1060 $\mathrm{kg/m^3}$ and a dynamic viscosity of $0.0035\ \mathrm{Pa \cdot s}$ [23]. We performed a steady-state CFD analysis to represent the peak systolic phase. At the inlet, we applied a velocity boundary condition with a prescribed volumetric flow rate. Because the patient-specific inlet cross-sectional areas naturally varied, we calculated a specific volumetric flow rate ($Q_{in}$) for each geometry to ensure physiological consistency across the cohort [24]. We prescribed a fully developed parabolic velocity profile at the inlet using a custom field function in STAR-CCM+ [19]. The spatial velocity distribution was mathematically formulated as a function of the target flow rate and the local radial coordinate ($r$) relative to the maximum radius ($R$), defined by the proportional term $R^2 - r^2$. To conserve the target flow rate, this local velocity term was normalised by its surface integral computed across the patient-specific inlet area. This scaling ensured that, despite differing flow rates, the boundary definition consistently yielded a physiological velocity profile with a peak central velocity of approximately 0.45 m/s [25], which accurately reflects the resting haemodynamics of the infrarenal abdominal aorta rather than the higher velocities typically observed in the descending thoracic aorta. This peak velocity, measured in AAA patients proximal to the aneurysm [25], is lower than in healthy young adults. Using 4D flow magnetic resonance imaging, Trenti et al. [26] reported segment-averaged peak-systolic velocities, defined as the spatial mean velocity across the entire luminal volume of the segment at the timeframe of peak flow rate, in the infrarenal abdominal aorta of $0.65 \pm 0.10$ m/s in young men ($23.3 \pm 3.1$ years) and $0.49 \pm 0.12$ m/s in healthy elderly persons ($71.4 \pm 3.4$ years).

To justify the assumption of a laminar flow regime, the peak systolic Reynolds number ($Re$) was evaluated at the inlet boundary for all five patient geometries. The calculation utilised the blood properties defined above and the cross-sectional mean velocity, derived precisely from the fully developed parabolic profile. The resulting inlet Reynolds numbers were 748, 869, 1014, 1231, and 1286 across the cohort. Because the flow decelerates as it enters the expanded cross-sectional area of the aneurysm sac, the macroscopic Reynolds numbers downstream drop below these inlet values. As the absolute maximum $Re$ of 1286 remains below the critical transition threshold in pipe flow ($Re \approx 2300$), the flow was modelled as laminar.

At the outlet, we prescribed a constant static pressure of 0 mmHg (a Dirichlet boundary condition on pressure). In incompressible flow, the velocity field depends only on pressure differences and not on the absolute pressure level; this 0 mmHg value therefore only sets the reference level of the computed pressure field. As detailed in Section 2.5, to evaluate the true mechanical wall loading, we subsequently shifted this pressure field so that its mean over the region of interest equals the 120 mmHg physiological baseline. Finally, we treated the aneurysm walls as rigid and applied a no-slip boundary condition at the fluid-solid interface.

## 2.3 Solution Method

We performed the CFD simulations using the commercial software package Simcenter STAR-CCM+ (Version 2510), which employs the finite volume method for the spatial discretisation of the governing equations. To solve the Navier-Stokes equations, we used a segregated solver, with pressure–velocity coupling handled using the semi-implicit method for pressure-linked equations (SIMPLE). To ensure numerical stability and accuracy, we monitored the solution convergence by tracking the continuity and momentum residuals throughout the iterative process. We established a strict convergence criterion, considering the flow fields fully resolved when the residuals dropped below $10^{-6}$.

## 2.4 Mesh and Convergence Study

We generated computational grids using a polyhedral mesher coupled with a prism layer mesher within STAR-CCM+. Fig. 2a illustrates the exterior surface discretisation for a representative patient geometry, demonstrating the conformal polyhedral elements adapting smoothly to the complex patient-specific wall curvature. Fig. 2b displays a cross-sectional view of the mesh at the inlet, highlighting the structural transition from the dense polyhedral core within the lumen to the highly controlled boundary layers. To accurately capture the near-wall velocity and pressure gradients critical to our wall-loading analysis, we applied five specific parallel prism layers immediately adjacent to the rigid wall boundaries, as detailed in Fig. 2c.

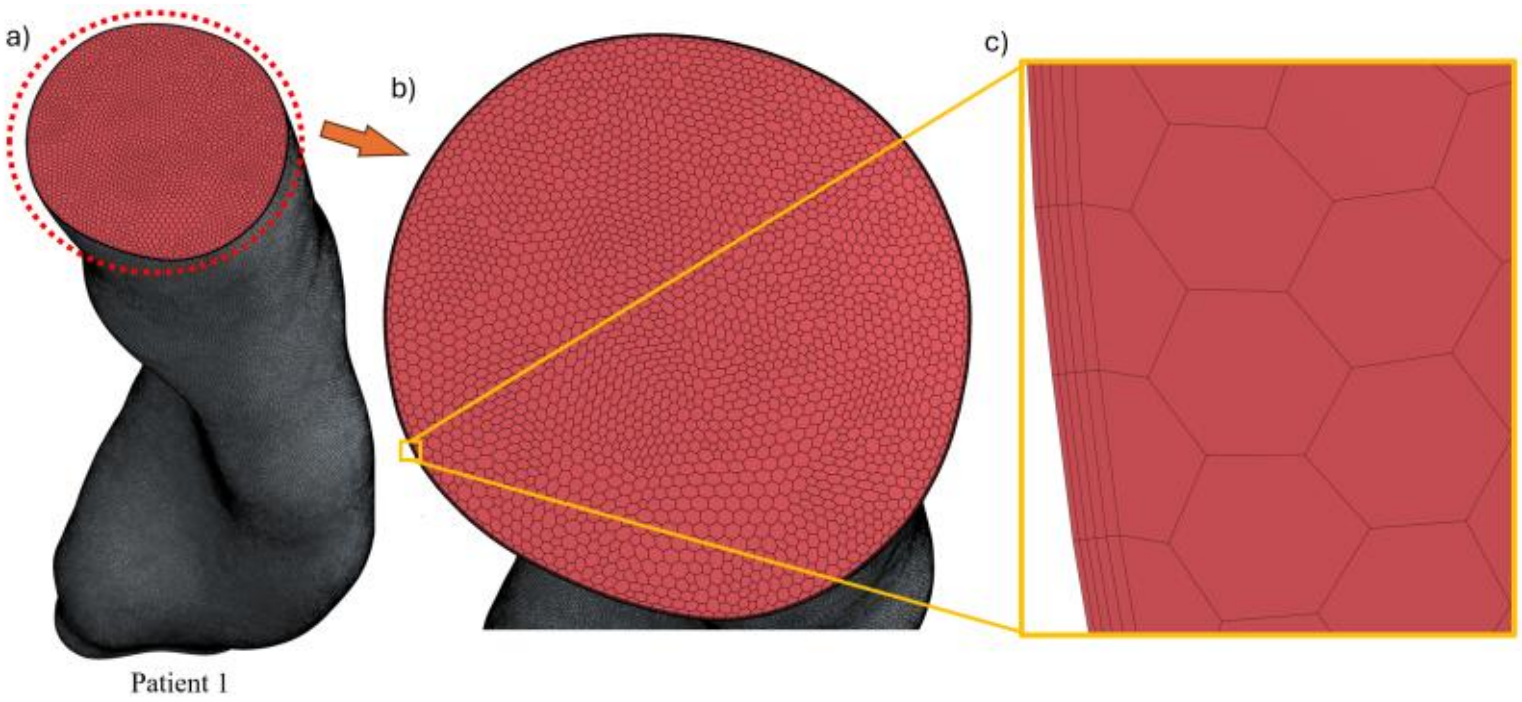

**Fig. 2.** Computational domain discretisation using a polyhedral and prism layer meshing strategy. a) Exterior surface mesh applied across the AAA geometry. b) Detailed cross-sectional view at the inlet boundary. c) Magnified view of the five parallel near-wall prism layers used to accurately resolve boundary layer gradients.

To ensure grid independence, a mesh convergence study was conducted on the first patient using four base sizes (1 mm to 0.125 mm). Because unstructured polyhedral nodes do not perfectly align across varying mesh densities, local convergence was assessed by comparing absolute pressure values at all wall nodes of the finest mesh within the region of interest (defined in Section 2.5). Data extraction was automated in MATLAB using a 3D scattered linear interpolant to map the discrete pressure fields onto these exact coordinates.

The finest mesh (0.125 mm) was designated as the ground truth. For each coarser mesh, the Normalised Root Mean Square Error (NRMSE) was calculated at these points using equation 1:

$$NRMSE = \frac{\sqrt{\frac{1}{N}\sum_{i=1}^{N}\left(P_{coarse,i} - P_{finest,i}\right)^2}}{\left|P_{finest,max} - P_{finest,min}\right|} \times 100 \tag{1}$$

where N=462,318, and the denominator represents the global pressure range of the finest mesh. The convergence results are summarised in Table 1.

**Table 1.** Summary of the mesh convergence study for the first patient sample, comparing total cell count, the Normalised Root Mean Square Error (NRMSE) over the region of interest, and simulation time (minutes). Simulations were executed using an Intel Core i9-13900K processor, 64 GB of RAM, and an NVIDIA RTX 4090 (24 GB) GPU.

| Base Size (mm) | Number of Cells | NRMSE (%) | Simulation Time (minutes) |
| --- | --- | --- | --- |
| 1 | 138,006 | 2.28 | 1 |
| 0.5 | 488,743 | 1.17 | 3 |
| 0.25 | 1,857,540 | 0.54 | 16 |
| 0.125 | 7,283,300 | Reference | 312 |

As demonstrated in Table 1, NRMSE decreased steadily as the mesh was refined. Refining the mesh from a 0.25 mm to a 0.125 mm base size resulted in an approximately fourfold increase in total cells (from 1,857,540 to 7,283,300) while yielding an improvement in accuracy of only 0.54%. Consequently, the 0.25 mm base size was selected as the optimal balance between numerical accuracy and computational efficiency, and this base size was applied to the remaining four patients.

## 2.5 Post-Processing and Data Analysis

We exported the discrete nodal coordinates (X, Y, Z) and the pressure drops from the STAR-CCM+ simulations. The resulting datasets were then processed using a custom computational framework in MATLAB (R2025a). Following the simulation, the proximal 15 mm and distal 5 mm of the geometry were cropped in post-processing to isolate a precise Region of Interest (ROI) free from boundary condition artefacts.

Because steady-state incompressible CFD solvers compute relative pressure, the raw pressure distributions must be shifted to reflect physiological conditions. To evaluate the true mechanical loading, we centred the pressure field by subtracting the spatial mean of the raw pressure over the ROI from each node and then adding a constant physiological baseline of 120 mmHg. This transformation ensured that the mean pressure over the ROI of each aneurysm wall was exactly 120 mmHg, allowing for a rigorous evaluation of local deviations.

We employed descriptive statistics, including the standard deviation, local deviation (the spatial pressure range divided by the 120 mmHg baseline), and Coefficient of Variation (CoV), to quantify the bulk non-uniformity across the entire aneurysm surface. To assess the severity of highly localised transitions, we calculated the spatial pressure gradients (mmHg/mm) directly on the wall. To maintain absolute mathematical accuracy and avoid smoothing artefacts, we performed this spatial differentiation directly on the raw point cloud data using a discrete K-Nearest Neighbours (KNN, $k=5$) algorithm, rather than fitting arbitrary splines or continuous surfaces.

# 3 Results

## 3.1 Haemodynamics and Velocity Profiles

We successfully simulated peak systolic blood flow across all five patient-specific models. Fig. 3a demonstrates the full three-dimensional fluid domain for a representative case (Patient 1). The magnified top-down cross-sectional contour map (Fig. 3b) and the corresponding oblique three-dimensional velocity profile plot (Fig. 3c) confirm a symmetric, fully developed parabolic flow distribution at the inlet. At peak systole, the maximum velocity reached 0.45 m/s at the centre of the lumen, directly aligning with our targeted physiological boundary conditions.

As the blood entered the dilated aneurysm sacs, we visualised the resulting fluid kinematics using three-dimensional flow streamlines coloured by pressure drop. Because of the sudden cross-sectional expansion inherent to the aneurysm geometries, the flow encounters an adverse pressure gradient, forcing the laminar boundary layer to detach from the vessel walls. This geometric expansion induces distinct, patient-specific flow phenomena across all five models. In Patient 1 (Fig. 4a), a localised flow separation forms distal to the neck, giving rise to a pronounced, swirling recirculation zone within the lower right expansion of the aneurysm sac. Patient 2 (Fig. 4b) displays highly aligned streamlines along its curved lumen. This leads to an accelerated flow path that generates a distinct localised pressure drop near the distal outlet boundary. In the highly bulbous geometry of Patient 3 (Fig. 4c), the massive cross-sectional expansion results in widespread flow deceleration and a dense, complex recirculation vortex that occupies nearly the entire volume of the aneurysm sac. Patient 4 (Fig. 4d) exhibits a severely angulated proximal neck, which forces the high-velocity inlet jet to deviate sharply and impinge directly against the outer arterial wall at the primary bend, creating a localised high-pressure zone. Lastly, Patient 5 (Fig. 4e) presents a more symmetrical, fusiform expansion where peripheral helical streamlines envelop a central high-velocity core. Universally, these complex, geometry-driven kinematic features create the localised dynamic forces that directly govern the pressure distributions acting on the vessel walls.

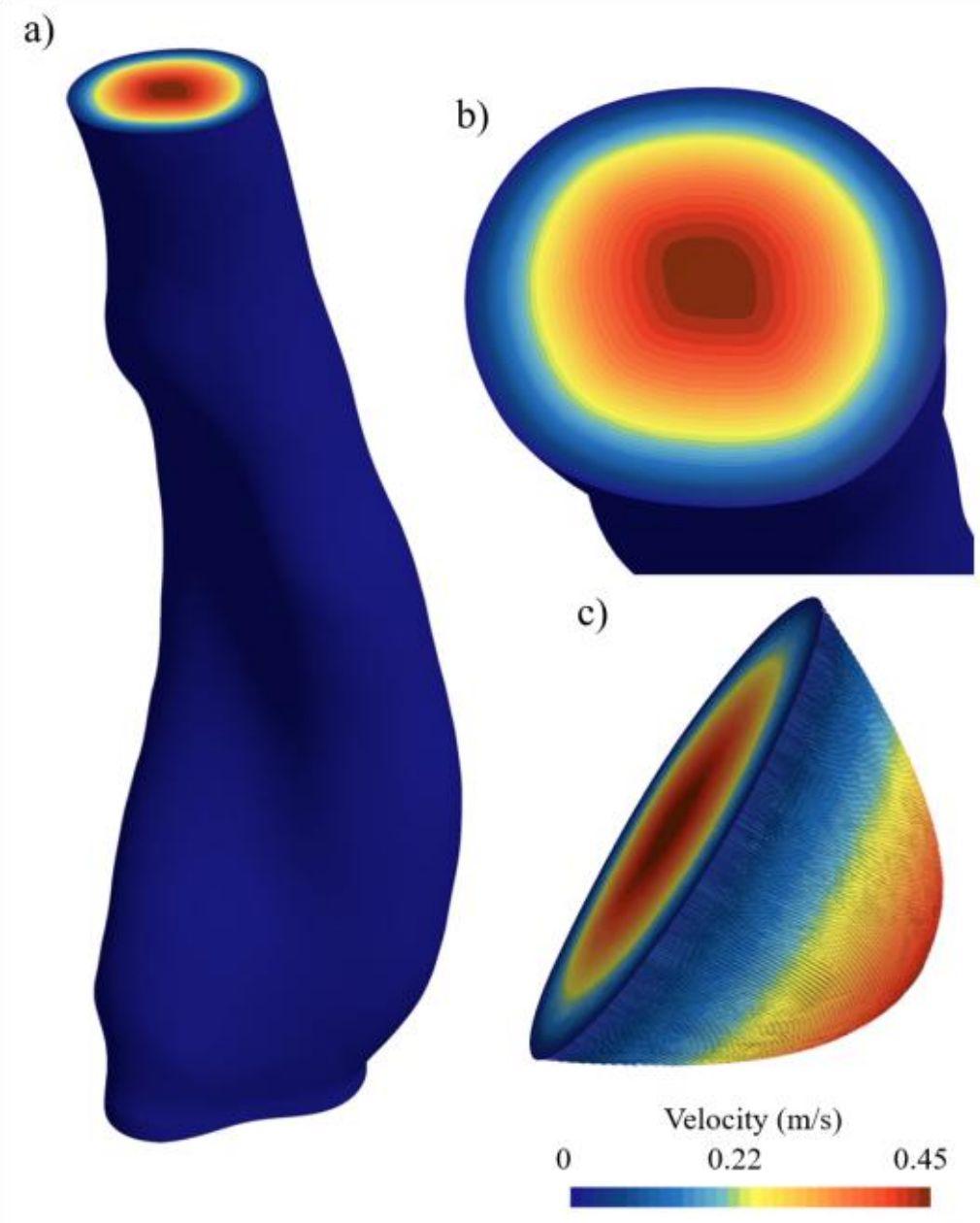

**Fig. 3.** Peak systolic inlet boundary condition for a representative model (Patient 1). a) Fluid domain overview illustrating the velocity field development from the proximal boundary. b) Magnified top-down view of the velocity magnitude contour map at the inlet cross-section, demonstrating a symmetric, fully developed flow profile. c) Oblique three-dimensional velocity profile plot confirming the concentric parabolic flow distribution and vector alignment, reaching a targeted peak systolic velocity of 0.45 m/s at the lumen centre.

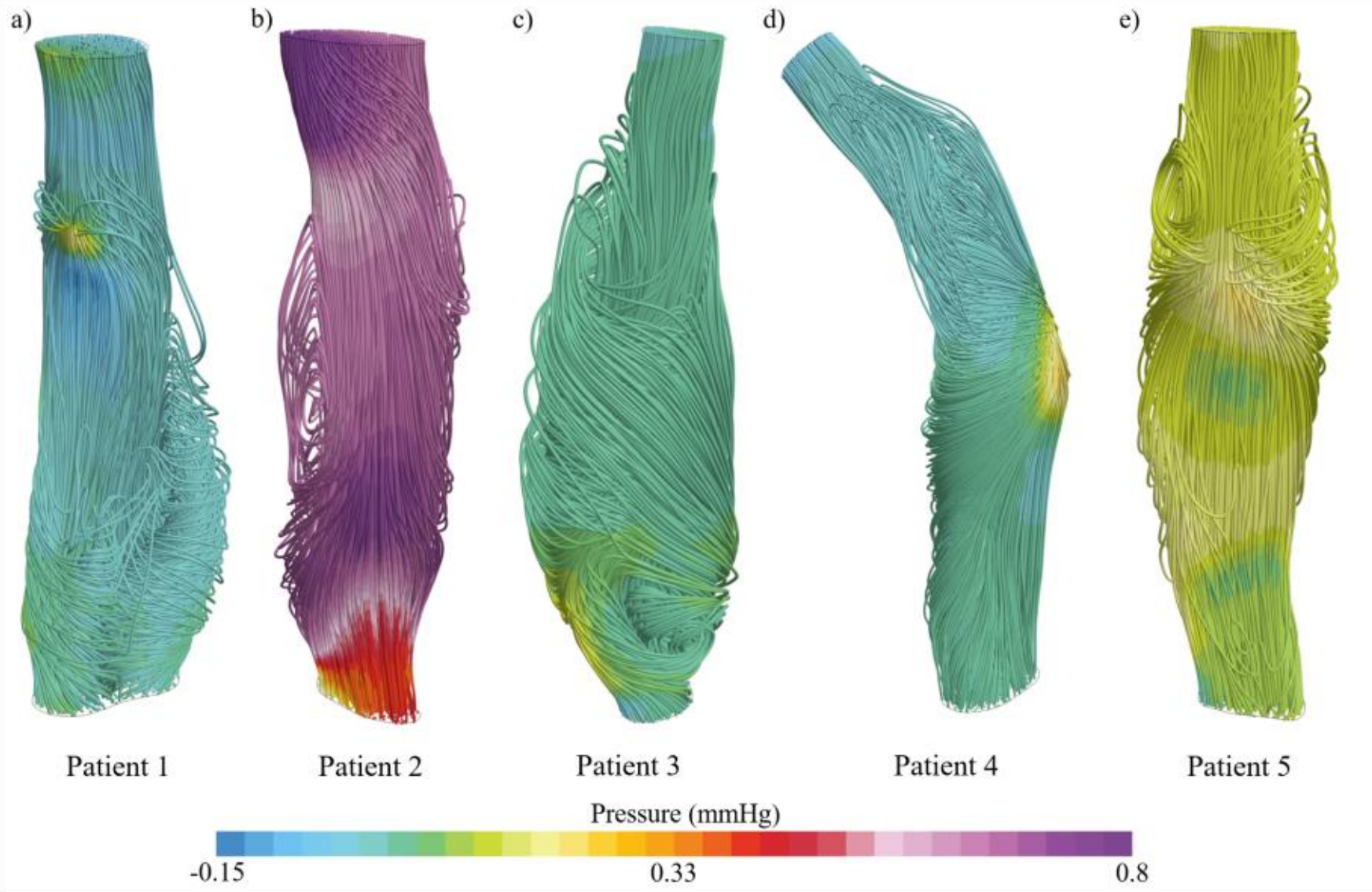

**Fig. 4.** Three-dimensional fluid kinematics and pressure drop distributions across the five patient-specific AAA geometries. a) Patient 1 illustrating localised flow separation and a downstream recirculation zone on the right side of the sac. b) Patient 2 demonstrating streamlined flow development coupled with an accelerated pressure drop near the distal outlet. c) Patient 3 showing complete flow deceleration and a massive recirculation vortex filling the bulbous sac. d) Patient 4 highlighting severe proximal neck angulation leading to direct jet impingement along the outer wall curvature. e) Patient 5 presenting a symmetrical fusiform flow profile characterised by peripheral helical streamlines wrapping around a central core.

## 3.2 Spatial Pressure Distribution on the AAA Wall

To evaluate the mechanical loading environment acting on the inner wall surface at peak systole, the localised pressure distributions were examined in three-dimensional space. Fig. 5a–e illustrates the 3D absolute pressure distributions across the five reconstructed aneurysm geometries, with values ranging from 119.70 to 120.21 mmHg. These topologies visually demonstrate that the fluid pressure acting on the wall is not perfectly uniform, showing clear regional variations that correspond directly to the complex flow kinematics resolved in the streamline analysis. Localised flow separation and the formation of stagnant recirculation zones generate distinct regions of lower pressure, depicted in blue, which are prominently visible just distal to the proximal neck in Patient 1 and Patient 2. Conversely, high-momentum fluid structures cause regional pressure elevations, shown in red, where the main flow jet is deflected against the arterial wall. This effect is most pronounced in Patient 4, where severe neck angulation directs the inlet jet into a concentrated high-pressure impingement zone on the outer curvature of the wall. The lowest pressure in the cohort (119.70 mmHg) occurs at the distal end of Patient 2, where the flow accelerates towards the narrowing outlet (Fig. 5b).

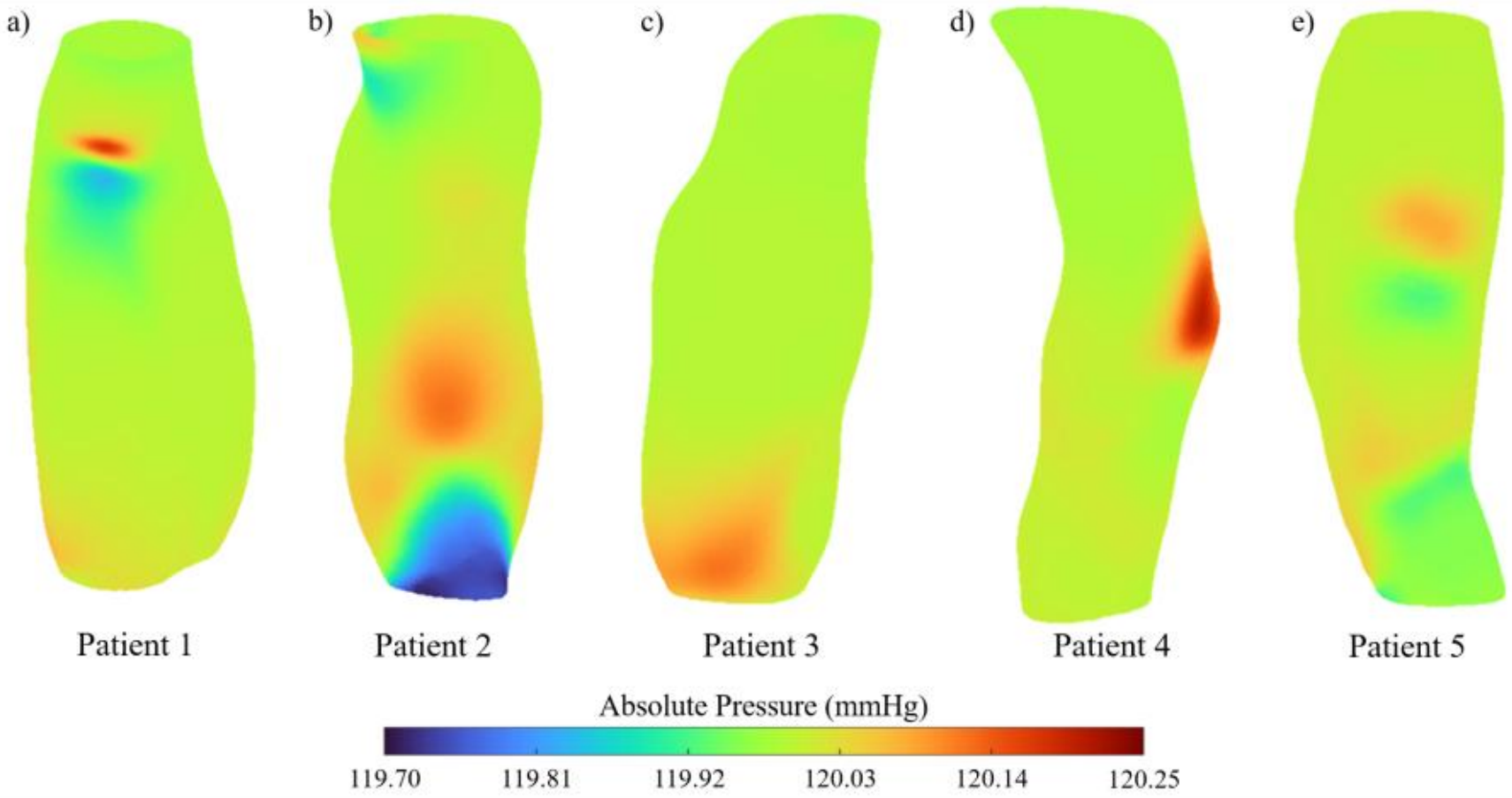

**Fig. 5.** Spatial mapping of the mechanical loads acting on the aneurysm walls at peak systolic conditions. a–e) 3D absolute pressure distributions obtained by shifting the CFD pressure field so that its mean over the ROI equals the 120 mmHg baseline for Patients 1 through 5. The topological maps highlight the direct relationship between geometry-driven flow features and regional wall loading, illustrating localised high-pressure impingement zones in red and lower-pressure separation or recirculation zones in blue.

## 3.3 Statistical Evaluation of the Uniform Pressure Assumption

The frequency distributions of the absolute pressure values (Fig. 6) reveal that the statistical footprint of these variations is exceptionally small. Across the entire cohort, the histograms exhibit highly leptokurtic (peaked) profiles. This demonstrates that the vast majority of the aneurysm wall experiences pressures that tightly cluster in immediate proximity to the 120 mmHg baseline. While minor asymmetric tails are visible, the sheer volume of nodes residing within a $\pm 0.15$ mmHg band effectively dilutes the macroscopic impact of the regional extremes, such as a slight leftward skew in Patient 2 due to the flow acceleration and pressure drop near its distal outlet, and a microscopic rightward tail in Patient 4 corresponding to its impingement zone.

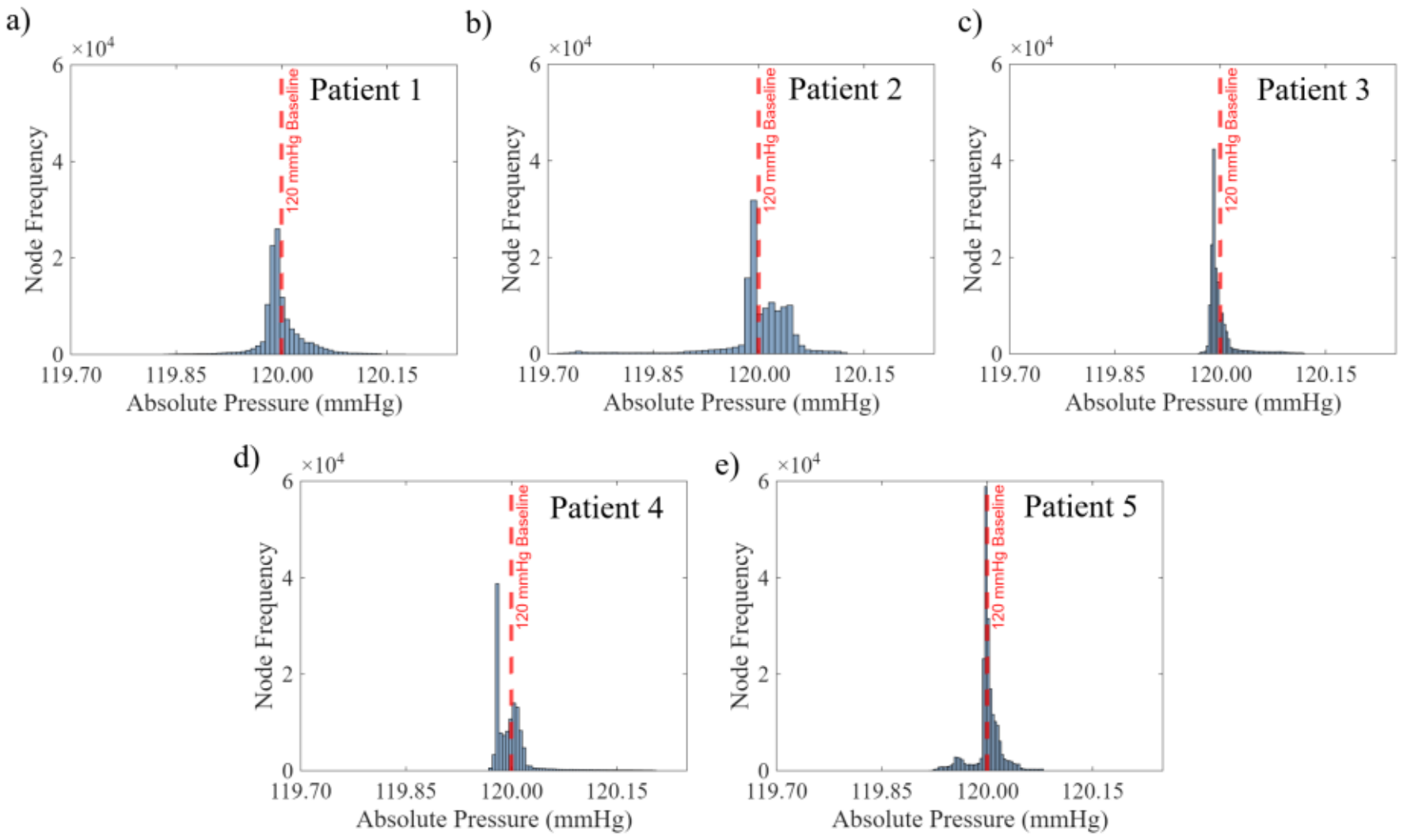

**Fig. 6.** Histograms of absolute wall pressure at the ROI nodes of Patients 1 to 5 (a–e). The distributions are sharply peaked, with most nodes lying close to the assumed uniform load of 120 mmHg (red dashed line). The narrow pressure distributions across all five patient models indicate that the localised pressure peaks and valleys observed in the 3D topologies are statistically minor, confirming that the bulk of the aneurysm wall experiences near-baseline pressure.

To further assess the severity of the transitions between these pressure zones, we calculated the spatial pressure gradients (mmHg/mm) directly on the wall surface. Fig. 7 displays the 3D spatial gradient maps. The figures highlight that elevated gradients are strictly confined to precise, focal anatomical locations. The highest gradients manifest only where the flow forcefully interacts with the wall or accelerates sharply, such as just distal to the proximal neck of Patient 1 and at the narrowing distal end of Patient 2 (both peaking at about 0.07 mmHg/mm), whereas the impingement zone of Patient 4 reaches only about 0.03 mmHg/mm.

Although our analysis confirms the presence of complex haemodynamics and localised spatial non-uniformity, the absolute magnitude of these pressure variations is biomechanically negligible. To rigorously quantify the deviation introduced by the uniform pressure assumption, we extracted the spatial pressure range and the corresponding local deviation for each aneurysm geometry (Table 2). Across the five patient samples, the spatial pressure ranges varied from 0.15 mmHg (Patient 3) to 0.42 mmHg (Patient 2). Consequently, when evaluating this range relative to the 120 mmHg baseline load, the local deviation did not exceed 0.35% in any patient. Furthermore, the spatial Coefficient of Variation (CoV) remained at or below 0.04% across all regions of interest. Because this spatial variability is exceptionally low, we definitively conclude that the assumption of a constant pressure load applied to the aneurysm wall in macroscopic biomechanical analyses is justified.

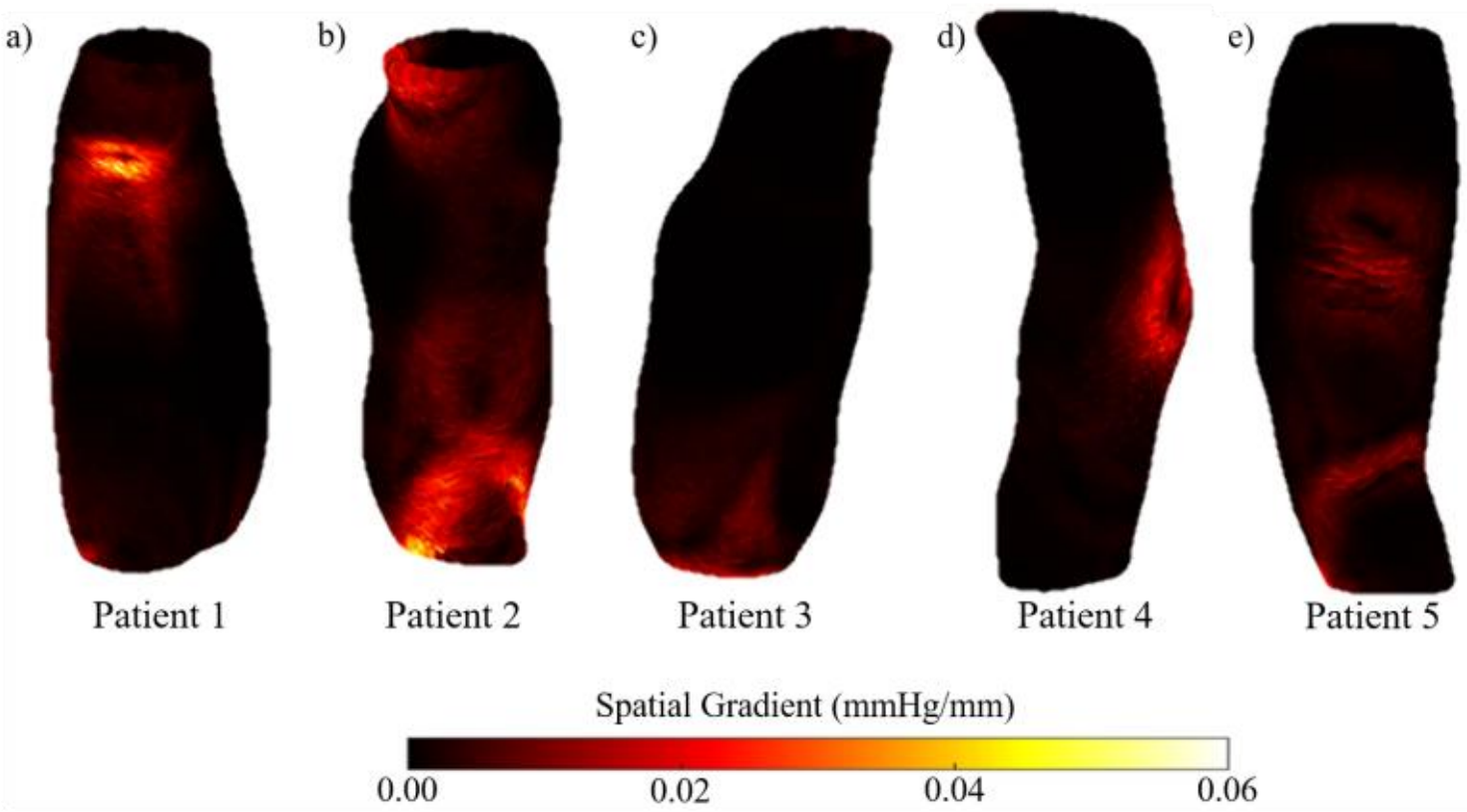

**Fig. 7.** Three-dimensional mapping of spatial pressure gradients (mmHg/mm) acting on the aneurysm walls of Patients 1 to 5 (a–e). The highest gradients (yellow/white) are confined to a few local regions, such as sites of flow separation, flow acceleration or jet impingement, rather than being spread across the sac.

**Table 2.** Wall pressure statistics from the CFD simulations at peak systole. ROI: region of interest, i.e. the aneurysm wall after excluding the proximal 15 mm and distal 5 mm of the geometry (Section 2.5); ROI Nodes: number of wall nodes within the ROI; Spatial Pressure Range: difference between the maximum and minimum absolute pressure in the ROI; Local Deviation: this range divided by the 120 mmHg baseline; CoV: coefficient of variation (standard deviation divided by the mean) of the absolute pressure in the ROI.

| Patient | ROI Nodes | Spatial Pressure Mean (mmHg) | Absolute Pressure Min (mmHg) | Absolute Pressure Max (mmHg) | Spatial Pressure Range (mmHg) | Local Deviation (%) | CoV (%) |
| --- | --- | --- | --- | --- | --- | --- | --- |
| Patient 1 | 114,798 | 120.00 | 119.83 | 120.18 | 0.34 | 0.29 | 0.03 |
| Patient 2 | 128,461 | 120.00 | 119.70 | 120.12 | 0.42 | 0.35 | 0.04 |
| Patient 3 | 157,254 | 120.00 | 119.97 | 120.12 | 0.15 | 0.12 | 0.02 |
| Patient 4 | 127,083 | 120.00 | 119.97 | 120.21 | 0.24 | 0.20 | 0.03 |
| Patient 5 | 216,709 | 120.00 | 119.91 | 120.08 | 0.17 | 0.14 | 0.02 |

# 4 Discussion and Conclusion

The primary objective of this study was to rigorously evaluate whether the complex fluid kinematics inherent to AAAs induce spatial pressure variations severe enough to invalidate the assumption of uniform wall pressure used in macroscopic biomechanical risk assessments. Through CFD simulations, our results demonstrate that while complex flow phenomena (such as jet impingement and flow separation) are physically present, their resultant impact on spatial wall loading is biomechanically negligible. Across five morphologically distinct patient geometries, the spatial pressure range did not exceed 0.42 mmHg, corresponding to a local deviation of at most 0.35% relative to the 120 mmHg baseline load.

These findings provide critical validation for the computational methodologies predominantly utilised in current AAA biomechanical simulations. Highly efficient, semi-automated software platforms, such as BioPARR [5] and recent streamlined linear stress recovery implementations [15], rely on applying a uniform static mean pressure to analyse AAA wall stress and tension. Our statistical evaluation of the absolute pressure distributions (Fig. 6a–e) confirms that the vast majority of the aneurysm surface experiences pressures that deviate negligibly from the baseline. Because the maximum spatial Coefficient of Variation remains exceptionally low at 0.04% across all five models, it is evident that complex flow kinematics do not broadly disrupt the uniformity of macroscopic wall loading. Consequently, the assumption of a constant pressure load is directly justified for calculating macroscopic structural integrity, confirming that researchers can accurately evaluate overall wall stress without the need for computationally expensive, non-uniform fluid pressure mapping.

When examining the spatial variation of absolute wall pressure, our findings align closely with several AAA biomechanical simulation studies. Wolters et al. estimated flow-induced pressure variations to be in the order of 0.1 kPa (0.75 mmHg) compared to a 10 kPa (75 mmHg) baseline load [27]. Ultimately, our results strongly support the conclusion of Leung et al., whose FSI simulations showed flow-induced pressure variations of less than 120 Pa (0.9 mmHg) at peak systole and a difference of less than 1% in peak wall stress compared with static models [18]. This confirms that as long as the overall magnitude of the pressure is correctly matched between models, the purely spatial non-uniformity of the fluid pressure contributes a difference of less than 1% to the macroscopic structural loading.

The strength of our conclusion is underpinned by the use of five morphologically distinct patient geometries and the rigorous spatial discretisation employed in our CFD models. Drawing upon established best practices for generating reliable CFD ground truths in cardiovascular applications [23], we utilised polyhedral meshes with parallel near-wall prism layers to accurately resolve the boundary layer. As detailed in our convergence study, we determined that an optimal base size of 0.25 mm reduced the NRMSE relative to the finest mesh to 0.54% without unnecessary computational expense, so that discretisation errors are small compared with the reported local deviations of up to 0.35%.

This study has several limitations. The simulations were conducted assuming rigid vessel walls and evaluated exclusively under steady-state peak systolic conditions. While the rigid wall assumption neglects compliance, peak systole represents the moment of maximum flow velocity and maximum adverse pressure conditions. Therefore, the spatial pressure non-uniformity captured in this study represents a physiological peak loading state of a cardiac cycle during a resting condition, rather than an absolute physiological extreme; transient tracking would likely reveal more details about time-averaged spatial pressure distributions. Nevertheless, our work does not rule out the possibility of asynchronous timing of maximum pressure that would need to be investigated by comprehensive transient simulation over many heart cycles.

In conclusion, the assumption of a spatially uniform pressure load is mathematically robust and biomechanically justified for patient-specific AAA structural analyses. Resolving the full Navier-Stokes equations via steady-state CFD to map non-uniform pressures yields local deviations of at most 0.35%, offering no meaningful diagnostic advantage while requiring vastly greater computational resources. Therefore, future efforts to improve AAA rupture risk stratification may confidently assume uniform pressure distributions on the AAA wall, allowing researchers to focus computational power on resolving patient-specific geometries and wall kinematics.

## Acknowledgements

The authors wish to acknowledge funding from the National Health and Medical Research Council (NHMRC, Australia) through Ideas Grant no. APP2001689. Mohammad Najafidoust acknowledges the financial support provided by The University of Western Australia through the Scholarship for International Research Fees (SIRF, No. 75268) and the Intelligent Systems for Medicine Laboratory (ISML) Scholarship in Vascular Biomechanics (ISMLVB, No. 75251). Contributions of Christopher Wood and Jane Polce, radiology technicians at the Medical Imaging Department, Fiona Stanley Hospital (Murdoch, Western Australia) to patient image acquisition at Fiona Stanley Hospital, and Dr. Farah Alkhatib’s (The University of Western Australia) assistance in the acquisition of these images are gratefully acknowledged.